\documentclass[11pt]{article}

\usepackage[a4paper,margin=0.9in]{geometry}
\usepackage[T1]{fontenc}
\usepackage{lmodern}
\usepackage{microtype}
\usepackage{amsmath,amssymb,amsthm,mathtools}
\usepackage{booktabs,longtable,tabularx,array,multirow}
\usepackage{enumitem}
\usepackage{graphicx}
\usepackage{xcolor}
\usepackage{tikz}
\usetikzlibrary{arrows.meta,positioning,fit}
\usepackage{url}
\usepackage{xurl}
\usepackage[hidelinks]{hyperref}
\usepackage{caption}
\usepackage{float}

\hypersetup{
  pdftitle={Auditing AI-Assisted Mathematical Formalization with Lean~4:
A Case Study of Autonomy, Assisted Recovery, and Semantic Fidelity},
  pdfauthor={Md Motaleb Hossen Manik and Ge Wang}
}

\newcommand{\R}{\mathbb{R}}
\newcommand{\KL}{\operatorname{KL}}
\newcommand{\IG}{\operatorname{IG}}
\newcommand{\NIG}{\operatorname{NIG}}
\newcommand{\Normal}{\mathcal{N}}
\newcommand{\StudentT}{\operatorname{Student}\text{-}t}
\newcommand{\code}[1]{\texttt{#1}}

\title{Auditing AI-Assisted Mathematical Formalization with Lean~4:\\
A Case Study of Autonomy, Assisted Recovery, and Semantic Fidelity}
\author{
Md Motaleb Hossen Manik\\
\small Department of Computer Science, Rensselaer Polytechnic Institute\\
\small Troy, New York, USA\\
\small \texttt{manikm@rpi.edu}
\and
Ge Wang\\
\small Department of Biomedical Engineering, Rensselaer Polytechnic Institute\\
\small Troy, New York, USA\\
\small \texttt{wangg6@rpi.edu}
}
\date{}

\begin{document}
\maketitle

\begin{abstract}
Large language models (LLMs) can generate plausible mathematical formalizations, but kernel-checked proofs certify only the statements that were encoded and do not establish either source fidelity or how much of the development was autonomous. We present an artifact-centered case study of a 25-item normal--inverse-gamma variational-bottleneck derivation and investigate how autonomous formalization, assisted recovery, kernel certification, semantic reconstruction, and semantic fidelity can be evaluated separately. Under a fixed Lean~4 protocol, the autonomous run accepted 3 of 25 target items; one dependency-critical theorem exhausted its repair budget, leaving 21 downstream items unattempted. A separately reported assisted recovery completed all 23 modules and produced formal counterparts for all 25 items with only the standard Lean/Mathlib axioms \texttt{Classical.choice}, \texttt{Quot.sound}, and \texttt{propext}. Subsequent reconstruction and semantic adjudication classified 21 items as mathematically equivalent, two as notation/presentation changes, and two as broader in scope. Post-hoc Lean analysis provided 23 full and one partial target-excluding L1--B2 relation certificates; among the covered relations, five were bidirectional, one was definitional, and 18 established only the B2-to-L1 direction. Additional Lean--L2, de-identification, cross-model reconstruction, and controlled reviewer-sensitivity analyses further characterized the semantic chain and its limitations. In a 47-pair reviewer benchmark, Gemini achieved 47/47 and Grok 46/47 coarse classifications, with both detecting all 32 semantic-change controls. The historical metered application programming interface (API) cost for Stages A, B1, and C was \$18.76522. These results show that autonomous completion, assisted feasibility, kernel certification, formal preservation, and semantic judgment should be reported as distinct evidentiary claims.
\end{abstract}


\section{Introduction}\label{sec:intro}

Large language models (LLMs) are increasingly used to translate, manipulate, and generate mathematical text, while interactive theorem provers (ITPs) provide a qualitatively different form of assurance by checking formal statements and proofs against an explicit logical environment. Lean~4 is a modern ITP and functional programming language designed for extensible formal reasoning~\cite{lean4}, and Mathlib provides a large community-developed library of formal mathematics~\cite{mathlib}. Recent work has demonstrated LLM-based autoformalization of informal mathematics~\cite{wu2022,proofnet}, retrieval-augmented theorem proving in Lean~\cite{leandojo}, and evaluation methods that treat semantic faithfulness as distinct from syntactic validity or proof success~\cite{poiroux2025,mensfelt2026,faithfulness2026}.

These developments expose two separable problems. The first is an \emph{autonomy problem}: an eventual verified development may depend on interactive repair, reference code, retrieval, or human direction even when the initial system is evaluated as an autonomous formalizer. The second is a \emph{semantic problem}: the Lean kernel can establish that a formal proposition follows from its formal hypotheses, but it does not certify that this proposition is the one intended by an informal source. A formalization can therefore be provable while being weaker, stronger, differently quantified, or differently scoped than the statement it was intended to encode. Formal-specification validation likewise distinguishes ``is the specification internally valid?'' from ``is it the intended specification?''; recent LLM-assisted validation work makes the same distinction operational by testing specifications against independently generated positive and negative scenarios~\cite{cunha2025specvalidation}. These strands motivate an end-to-end question that proof success alone cannot answer: how should autonomous generation, assisted recovery, kernel checking, and source-to-formal semantic fidelity be separated within a single mathematical artifact chain?

This paper studies those distinctions in one research-mathematics case concerning the prior-relative canonical reduction of a normal--inverse-gamma (NIG) variational bottleneck. The mathematical case concerns identifiability, quotient structure, Kullback--Leibler (KL) minimization on fibers, exact variational reduction, and uncertainty allocation in evidential latent-variable models. The broader ELVAE framework is described in~\cite{wang2026elvae}. It is a useful audit target because the claims mix probability, optimization, asymptotics, invariance, uncertainty decomposition, and scope-sensitive quantification.

The study follows the same mathematical object through a staged chain of artifacts: a first mathematical rendering (L1), a protocol-constrained autonomous Lean attempt (B1), a separately identified assisted recovery (B2), a comment-stripped Lean-to-mathematics reconstruction (L2), semantic review and adjudication, and a post-hoc layer that tests specific relations and failure hypotheses without changing the historical record. The post-hoc analyses were designed after the historical Stage A--D outcomes were known; they are therefore reported explicitly as post hoc rather than as pre-specified parts of the original study. The design is a case study, not a population-level benchmark. Figure~\ref{fig:workflow} summarizes the study workflow, the reference-development input to B2, and the later audit layer.

Accordingly, our objective is to determine what each stage of an AI-assisted formalization workflow actually establishes, and to separate autonomous performance, assisted feasibility, formal proof validity, semantic preservation, and reproducibility claims.

The study addresses four research questions:
\begin{enumerate}[label=\textbf{RQ\arabic*:},leftmargin=2.0cm]
\item Under a fixed prompt, dependency policy, and repair budget, how far does the selected LLM autonomously formalize the 25-item L1 target in Lean~4?
\item After the autonomous run is completed, what can an explicitly assisted recovery achieve, and what does the Lean kernel certify about the resulting corpus?
\item How faithfully are the target items preserved across L1 $\rightarrow$ Lean $\rightarrow$ L2, and what additional evidence is provided by formal relation certificates, de-identification, cross-model reconstruction, and controlled semantic perturbations?
\item What provenance, failure modes, toolchain constraints, reproducibility limits, and metered costs arise in this workflow?
\end{enumerate}

The main contributions are:
\begin{enumerate}[leftmargin=1.8em]
\item \textbf{A protocol-specific autonomous trajectory.} B1 had 3/25 items accepted, exhausted its repair allowance on theorem-1, and left 21 downstream items unattempted under the dependency stop rule. The blocked items are not reported as independent model failures.
\item \textbf{A separately reported assisted recovery with provenance.} B2 completed all 23 modules and produced kernel-checked formal counterparts for all 25 L1 items while recording reuse of B1 and an earlier reference development rather than relabeling the result as autonomous.
\item \textbf{A directional formal preservation audit.} Post-hoc Lean certificates provide full target-excluding relation evidence for 23 inventory items and partial relation evidence for proposition-7. Five relations are bidirectional, one is definitional, and 18 are proved in the B2 $\Rightarrow$ L1 direction; the converses of those 18 were not attempted. Proposition-2 is reported separately: Claude Code compared the generated L1 and B2 closed-form KL and fiber formulas side by side under the direction of the first author, and the B2 target theorem is kernel-checked. This comparison is interpretive and non-independent, so proposition-2 is not counted as a target-excluding relation certificate. Proposition-7's certificate excludes one informal tie-handling sentence.
\item \textbf{A qualified Lean--L2 audit and reconstruction controls.} All 25 L2 items were related back to B2, with explicit disclosure that 11 of 22 statement schemas were adopted after reading rather than literally transcribed. E1 and E2 separately probe identifier dependence and model-family dependence.
\item \textbf{A controlled reviewer-sensitivity benchmark.} E3 specifies a coarse semantic-change rubric before reviewer exposure and tests 47 isolated statement pairs, allowing reviewer sensitivity and specificity to be separated from the historical whole-document Stage D review.
\item \textbf{A transparent reporting scheme for provenance and accounting.} The study separates model-facing configurations, request counts, metered API costs, assisted coding, manual review, toolchain information, stage boundaries, and authorship/provenance so that distinct evidentiary claims are not conflated.
\end{enumerate}
\section{Related Work}\label{sec:related}

This study sits at the intersection of formal proof, autoformalization, semantic validation, natural-language reconstruction, and LLM-based evaluation. These literatures support different parts of the audit rather than a single end-to-end benchmark: proof-assistant work motivates kernel certification, faithfulness and specification-validation work motivates source-to-formal checks, reconstruction work motivates the Lean-to-prose stage, and LLM-as-judge work informs the semantic-review design. We therefore review them separately before summarizing the evidential-learning literature that provides the mathematical case studied here.

\subsection{Formal proof assistants, autoformalization, and theorem proving}
Formal proof assistants encode propositions in a machine-checkable logic and require proofs whose correctness can be checked by a trusted kernel. Lean~4 combines theorem proving with an extensible programming environment~\cite{lean4}, while Mathlib supplies a broad reusable library~\cite{mathlib}. LLM-based autoformalization has shown that informal statements can be translated into useful formal specifications and synthetic formal data~\cite{wu2022}; ProofNet paired natural-language undergraduate mathematics with Lean formalizations and proofs~\cite{proofnet}; and LeanDojo provided infrastructure for programmatic theorem proving and premise retrieval in Lean~\cite{leandojo}. These systems evaluate different combinations of statement translation, proof construction, retrieval, and interaction, so their outcomes are most meaningful relative to the protocol under which they were obtained.

\subsection{Semantic faithfulness and specification validation}
Compilation and proof success are insufficient when the generated formal statement itself may have drifted. Poiroux et al.~\cite{poiroux2025} develop evaluation methods for statement autoformalization and emphasize alignment with semantic judgments. Mensfelt et al.~\cite{mensfelt2026} propose a broader framework for autoformalization tasks, while Mohammad and Sheikh~\cite{faithfulness2026} formulate the problem directly as semantic equivalence between natural-language and formal mathematical statements. A related formal-methods perspective treats validation of an intended specification as distinct from verification within that specification. Cunha and Macedo~\cite{cunha2025specvalidation}, for example, evaluate LLM-generated positive and negative test cases for validating Alloy specifications derived from natural-language requirements. The common lesson for the present work is that a proof assistant certifies the encoded object; evidence connecting that object to its intended source must be supplied separately.

\subsection{Formal-to-natural-language reconstruction}
Stage C is a formal-to-natural-language reconstruction rather than theorem proving. Recent work on mathematical informalization similarly uses LLMs to verbalize formal proof objects and then evaluates the resulting natural-language proof against an informal target. Hattori et al.~\cite{hattori2025informalization} translate formal proof steps into natural language and recursively summarize them along proof structure, including examples from Lean libraries. Such work supports the use of back-translation as an inspection aid, but it also underscores that natural-language reconstruction introduces an additional generative layer and therefore cannot replace the formal artifact as the authoritative object.

\subsection{LLM-based judging and agreement}
Using LLMs as evaluators is attractive because it scales beyond expensive human review, but the reliability of the judgment depends on task framing and can be affected by systematic bias. Zheng et al.~\cite{zheng2023judge} report high agreement with human preferences in MT-Bench and Chatbot Arena while also documenting position, verbosity, self-enhancement, and reasoning limitations. Chen et al.~\cite{chen2024judge} show that both human and LLM judges can be vulnerable to multiple judgment biases, and Raina et al.~\cite{raina2024judge} demonstrate adversarial fragility in zero-shot LLM assessment. These findings motivate the present separation between a historical whole-document review and E3's isolated controlled-pair sensitivity test. Inter-reviewer agreement in E3 is summarized with Cohen's $\kappa$, a chance-corrected agreement statistic for nominal labels~\cite{cohen1960}.

\subsection{Evidential learning and NIG latent models}
Variational autoencoders represent observations through learned latent distributions and optimize reconstruction together with variational regularization~\cite{kingma2014,rezende2014}. Evidential methods introduce higher-order distributional parameterizations to represent uncertainty~\cite{sensoy2018,amini2020}. NIG parameterizations have been used in evidential regression~\cite{amini2020} and in evidential latent-variable modeling~\cite{wang2026elvae}, while related evidential formulations have also been applied to latent-variable generative models~\cite{itkina2020,baykal2024}. Prior analyses have also shown that uncertainty quantities induced by particular loss constructions can be non-identifiable or behave in unintuitive ways~\cite{bengs2022,meinert2023}. The mathematical source for this study, an author-provided manuscript by G. Wang, develops a quotient-and-section treatment of an NIG latent bottleneck and an exact prior-relative variational reduction. The present paper does not reassess the novelty of that theory; it uses the derivation as the target of the formalization audit. 

Taken together, prior work provides strong methods for autoformalization and theorem proving~\cite{wu2022,proofnet,leandojo}, semantic-faithfulness and specification validation~\cite{poiroux2025,mensfelt2026,faithfulness2026,cunha2025specvalidation}, formal-to-natural-language reconstruction~\cite{hattori2025informalization}, and model-based evaluation~\cite{zheng2023judge,chen2024judge,raina2024judge}. The present study uses these strands as separate evidentiary layers rather than treating proof success as a single end-to-end correctness signal. Its focus is therefore not a new theorem-proving benchmark or a reassessment of the underlying NIG theory, but a provenance-aware audit of how autonomous formalization, assisted recovery, kernel checking, reconstruction, and semantic judgment interact within one research-mathematics workflow.

\section{Mathematical Case Study and Target Inventory}\label{sec:math}

This section defines the mathematical target at the level needed to interpret the formalization experiment. We first state the NIG hierarchy and parameterization, then introduce the quotient coordinates, fiber, prior-relative selector, and uncertainty-allocation quantities that recur throughout the audit. We finally map this theory into the 25-item L1 inventory used as the unit of analysis. The purpose is not to re-derive the source theory in full, but to make the scope, notation, and claim structure explicit before discussing the formalization workflow.

\subsection{NIG hierarchy and parameterization}\label{sec:nig}
For editorial clarity, this paper uses $V$ for the latent variance and $q$ for a quotient state. In the generated L1 artifact, the corresponding notation is $X=\sigma^2$, $x=(\gamma,\alpha,s)$, $s=\beta(1+1/\nu)$, and $t=1/\nu$. Here we write $V$ for $X$, $q$ for $x$, and $c$ for $s$, while retaining $\nu$ directly rather than using $t$ wherever possible. The original study artifacts themselves are unchanged.

For one latent coordinate and conditioning input $y$, let
\begin{equation}
V=\sigma^2\sim \IG(\alpha,\beta),\qquad
\mu\mid V\sim \Normal\!\left(\gamma,\frac{V}{\nu}\right),\qquad
z\mid \mu,V\sim \Normal(\mu,V),
\label{eq:nig-hierarchy}
\end{equation}
where $\gamma\in\R$ and $\nu,\alpha,\beta>0$. We use the inverse-gamma (IG) parameterization
\begin{equation}
f_{\IG}(v;\alpha,\beta)
=\frac{\beta^{\alpha}}{\Gamma(\alpha)}v^{-\alpha-1}\exp\!\left(-\frac{\beta}{v}\right),\qquad v>0.
\label{eq:ig-density}
\end{equation}
The induced joint law of $(\mu,V)$ is denoted $\NIG(\gamma,\nu,\alpha,\beta)$. A complete hierarchical prior is
\begin{equation}
p_0=\NIG(\gamma_0,\nu_0,\alpha_0,\beta_0),\qquad \nu_0,\alpha_0,\beta_0>0.
\label{eq:prior}
\end{equation}
The four-coordinate objective in L1 has the form
\begin{equation}
\mathcal J_4(\gamma,\nu,\alpha,\beta;y)
=L_{\mathrm{rec}}(\mathcal L(z);y)
+\lambda\,\KL\!\left[\NIG(\gamma,\nu,\alpha,\beta)\Vert p_0\right],
\qquad \lambda>0,
\label{eq:j4}
\end{equation}
where the reconstruction functional depends on the hierarchy only through the marginal law of $z$.

For later audit terminology, let $C(p,p_0)$ denote the explicit closed-form forward divergence obtained by integrating the stated NIG joint densities. The source/L1 proposition corresponding to the explicit NIG divergence derives
\begin{equation}
\KL\!\left[\NIG(p)\Vert\NIG(p_0)\right]=C(p,p_0)
\label{eq:kl-identification}
\end{equation}
for admissible parameter tuples by decomposing the joint KL into the inverse-gamma KL and the conditional Gaussian KL, and then gives the corresponding restriction to each fiber. The B2 proposition-2 target theorem states the same measure-theoretic KL identity, while the associated B2 definitions give the same closed form and fiber function. A later target-excluding relation theorem assumes Eq.~\eqref{eq:kl-identification} rather than using the proposition-2 theorem. Because that assumption is the central identity being compared, the target-excluding theorem is not counted in this paper as independent semantic-relation evidence for proposition-2. Instead, Claude Code performed a side-by-side reading of the generated L1 formula and the B2 closed-form/fiber definitions under the direction of the first author and judged the formulas to match; this comparison was not itself machine-checked. The B2 target theorem is independently kernel-checked within the formal corpus, and downstream B2 modules use that kernel-checked theorem through the recorded dependency structure.

\subsection{Quotient, fiber, and prior-relative selector}\label{sec:quotient}
Marginalization gives
\begin{equation}
z\mid y\sim \StudentT_{2\alpha}\!\left(\gamma,\frac{c}{\alpha}\right),
\qquad
c=\beta\left(1+\frac{1}{\nu}\right).
\label{eq:quotient-coordinate}
\end{equation}
Thus the predictive law depends on the NIG quadruple through the three coordinates
\begin{equation}
q=(\gamma,\alpha,c).
\end{equation}
The quotient map is
\begin{equation}
\pi(\gamma,\nu,\alpha,\beta)=(\gamma,\alpha,c),
\end{equation}
and the one-dimensional fiber over $q$ is
\begin{equation}
\mathcal F_q
=\left\{\left(\gamma,\nu,\alpha,\frac{c\nu}{1+\nu}\right):\nu>0\right\}.
\label{eq:fiber}
\end{equation}
A quotient state therefore fixes the predictive law but not the internal allocation between $\nu$ and $\beta$.

The source theory selects one representative from each fiber by minimizing the forward NIG divergence to the complete prior:
\begin{equation}
(\nu_{\mathrm{can}},\beta_{\mathrm{can}})
=\arg\min_{\nu>0,\ \beta=c\nu/(1+\nu)}
\KL\!\left[\NIG(\gamma,\nu,\alpha,\beta)\Vert p_0\right].
\label{eq:selector-def}
\end{equation}
Writing
\begin{equation}
B=\frac{\nu_0}{2}+\frac{\alpha}{c}
\left[\beta_0+\frac{\nu_0}{2}(\gamma-\gamma_0)^2\right],
\end{equation}
the selected representative is
\begin{align}
\nu_{\mathrm{can}}
&=B-\alpha_0-\frac12
+\sqrt{\left(B-\alpha_0-\frac12\right)^2+2B},\\
\beta_{\mathrm{can}}
&=c\frac{\nu_{\mathrm{can}}}{1+\nu_{\mathrm{can}}}.
\label{eq:selector-closed}
\end{align}
The same partial minimization yields a reduced three-coordinate objective with the same infimum as the original four-coordinate objective for every positive KL weight in the source formulation.

\subsection{Uncertainty allocation and ordinal score}\label{sec:uncertainty}
When $\alpha>1$, the selected hierarchy admits the variance decomposition
\begin{align}
u_{\mathrm{var}}
&=\mathbb E[V\mid y]
=\frac{c}{\alpha-1}\frac{\nu_{\mathrm{can}}}{1+\nu_{\mathrm{can}}},\\
u_{\mathrm{epi}}
&=\operatorname{Var}(\mu\mid y)
=\frac{c}{\alpha-1}\frac{1}{1+\nu_{\mathrm{can}}},
\end{align}
so that
\begin{equation}
\frac{u_{\mathrm{epi}}}{u_{\mathrm{var}}}=\frac{1}{\nu_{\mathrm{can}}}.
\label{eq:ratio}
\end{equation}
With
\begin{equation}
\rho_0=\frac{2\beta_0}{\nu_0},
\qquad
T=\frac{c}{\alpha\left[(\gamma-\gamma_0)^2+\rho_0\right]},
\label{eq:T}
\end{equation}
the source theory shows that $1/\nu_{\mathrm{can}}=g_{\nu_0,\alpha_0}(T)$ for an explicit strictly increasing transfer function. Thus, on the selected section, the inverse allocation is determined by the quotient state and the chosen prior rather than constituting an additional independently learned coordinate.

\subsection{The 25-item L1 target}\label{sec:inventory}
L1 contains 25 target items: 3 equations/definitions, 1 lemma, 6 theorems, 13 propositions, and 2 corollaries. A planning request mapped them to 23 Lean modules, M01--M23. Table~\ref{tab:inventory-summary} summarizes the inventory; Appendix~\ref{app:items} gives the complete item-level outcome table.

\begin{table}[t]
\centering
\small
\caption{Summary of the 25-item L1 target.}
\label{tab:inventory-summary}
\begin{tabular}{llp{10.6cm}}
\toprule
Item type & Count & Role in the case study\\
\midrule
Equation/definition & 3 & hierarchy, objective, reduced quantities\\
Lemma & 1 & inverse-gamma identities\\
Theorem & 6 & quotient, selector, reduction, score, prior family, bounds\\
Proposition & 13 & KL, uncertainty, aggregation, asymptotics, invariance, comparisons\\
Corollary & 2 & self-consistency and moment-form consequences\\
\midrule
Total & 25 & assigned to 23 Lean modules\\
\bottomrule
\end{tabular}
\end{table}

A reading-based post-hoc source-to-L1 audit identified seven named formal results in the source document and confirmed that all seven are represented among the 25 L1 items. The 25-item inventory is finer grained because it also separates definitions, lemma/theorem/proposition/corollary statements, and additional claims that are bundled differently in the source document. The earlier reference Lean development targeted the source document and predates L1; B2, by contrast, explicitly targets L1.

\section{Study Design and Methods}\label{sec:methods}

\begin{figure}[t]
\centering
\begin{tikzpicture}[
  node distance=4mm and 4mm,
  box/.style={draw,rounded corners,align=center,minimum height=11mm,text width=0.155\linewidth,font=\footnotesize},
  smallbox/.style={draw,rounded corners,align=center,text width=0.19\linewidth,font=\footnotesize},
  arrow/.style={-{Latex[length=2mm]},thick},
  input/.style={-{Latex[length=1.8mm]},densely dotted},
  audit/.style={-{Latex[length=1.8mm]},densely dashed}
]
\node[box] (a) {Stage A\\specification $\rightarrow$ L1\\1 OpenAI request};
\node[box,right=of a] (b1) {B1 autonomous\\L1 $\rightarrow$ Lean\\3/25 accepted};
\node[box,right=of b1] (b2) {B2 assisted\\23/23 modules\\25/25 counterparts};
\node[box,right=of b2] (c) {Stage C\\stripped Lean $\rightarrow$ L2\\retry completed};
\node[box,right=of c] (d) {Stage D\\two reviewer chats\\adjudication by the first author};
\draw[arrow] (a)--(b1);
\draw[arrow] (b1)--(b2);
\draw[arrow] (b2)--(c);
\draw[arrow] (c)--(d);
\node[smallbox,above=8mm of b2] (r) {Earlier reference Lean development\\B2 input only};
\draw[input] (r.south)--(b2.north);
\node[smallbox,below=12mm of b2,text width=0.55\linewidth] (p) {Post-hoc validation: source/L1 mapping; reference and B2 provenance; B1 corrected-gate replay; M03/dependency analysis; L1--B2 relation certificates; Lean--L2 audit; E1 de-identified reconstruction; E2 cross-model reconstruction; E3 controlled reviewer pairs};
\draw[audit] (a.south) |- (p.west);
\draw[audit] (b1.south)--(p);
\draw[audit] (b2.south)--(p.north);
\draw[audit] (c.south)--(p);
\draw[audit] (d.south) |- (p.east);
\end{tikzpicture}
\caption{Study workflow and post-hoc validation layer. Solid arrows show the Stage A--D flow; the dotted arrow marks the earlier reference development as an allowed B2 input; dashed arrows show post-hoc audits that inspect multiple stages rather than extend the main pipeline.}
\label{fig:workflow}
\end{figure}
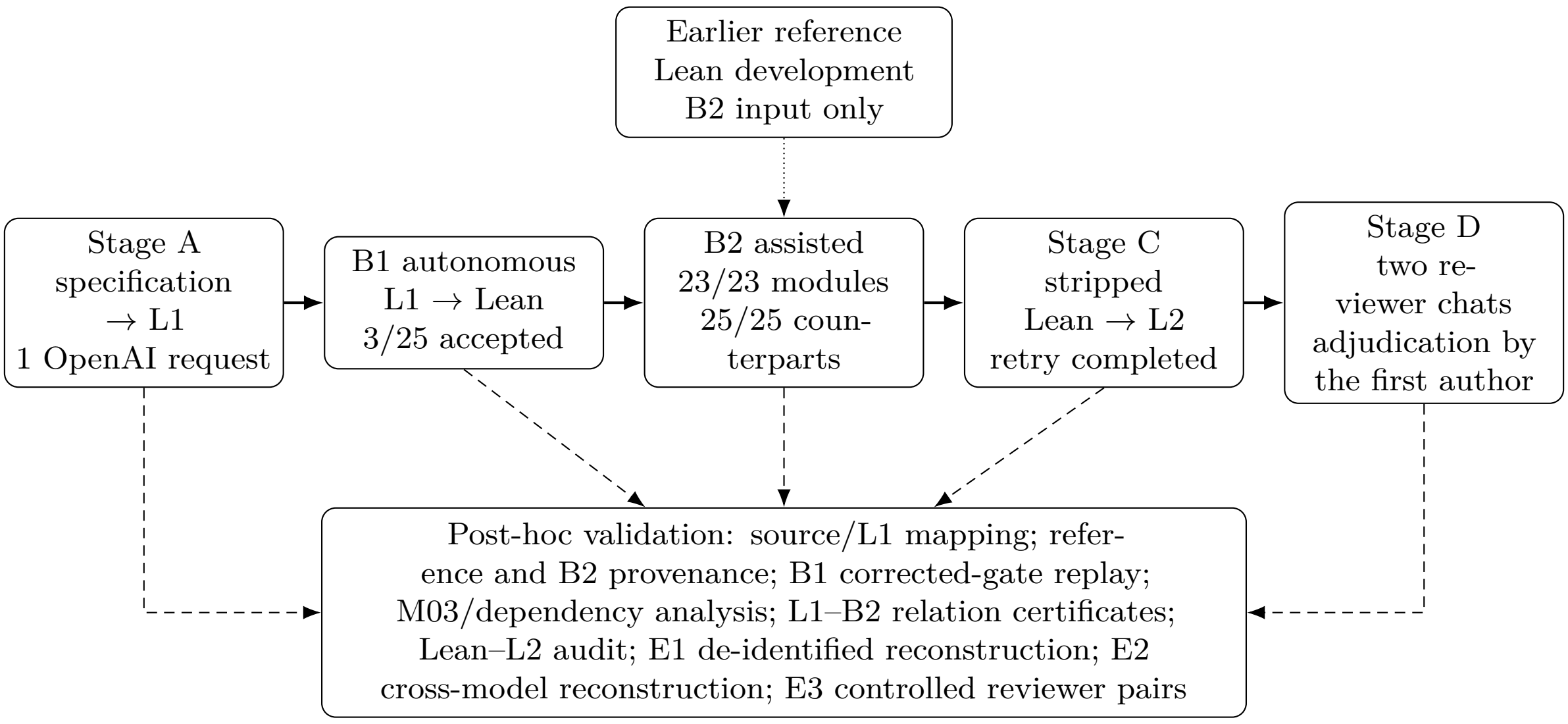

This section describes the experimental protocol, artifact flow, and evidence boundaries used to keep autonomous, assisted, formal, and semantic claims separate. Figure~\ref{fig:workflow} provides the overall workflow; the following subsections specify the allowed inputs, stopping rules, formal-certification checks, model settings, semantic-review procedure, post-hoc controls, and accounting conventions. The emphasis is on traceability of the recorded trajectory and on preventing later assisted work from being conflated with the autonomous experiment.

\subsection{Study workflow and stage separation}\label{sec:design}
The study is an artifact-centered single-case experiment. An author-provided mathematical source document served as the reference artifact from which the Stage A specification was derived and against which the later source-to-L1 audit was conducted. No empirical dataset is used. The primary units of analysis are the 25 L1 target items, the 23-module B1 plan, attempted module candidates, the complete B2 corpus, the Stage C reconstruction, the Stage D item classifications, and the post-hoc relation/control artifacts. The original Stage A--D study was completed before any post-hoc validation began. The post-hoc work was designed after the historical outcomes were known; it therefore probes specific failure hypotheses and strengthens provenance or relation evidence, but it does not retrospectively convert those analyses into pre-specified parts of the original study and does not alter any historical response or classification. The stage-boundary artifacts used as downstream inputs were committed at each boundary and then used without modification in later stages.

The public companion repository is code-only. It contains the B2 Lean corpus, the earlier reference development, the publishable post-hoc Lean relation/audit modules, the de-identified E1 Lean corpus, verification utilities, and the pinned build environment. Non-code research records used to reconstruct the historical generation, review, and post-hoc analyses are maintained separately and are not part of the public software release.

\subsection{Stage A: results-withheld specification to L1}\label{sec:stage-a}
The author-approved Stage A specification stated the NIG hierarchy, complete prior, optimization objective, dependence of reconstruction on the predictive marginal, and the mathematical questions to be resolved. Derived quotient coordinates, closed-form selectors, theorem conclusions, and the final source derivation were withheld from the paid generation request. The draft specification was prepared with Claude Code using Claude Opus 5.5. That agent had access to the source document and its results. Accordingly, Stage A is described as \emph{results-withheld}, not as blind or independent rediscovery. A local session log records Claude Code version 2.1.283 and model \code{claude-opus-5-5}; the stage records do not independently preserve the Claude Code version.

One OpenAI Responses API request used the provider-returned identifier \code{gpt-6-astra}, high reasoning effort, \code{store=false}, no temperature parameter, and a maximum output allowance of 96,000 tokens. The resulting 1,367-line generated L1 document was committed before Stage B and then used unchanged.

\subsection{Stage B1: protocol-constrained autonomous formalization}\label{sec:b1-method}
A planning request mapped the 25 L1 items to 23 modules and generated the dependency graph. Each module request received the full L1, its assigned target/context, and signatures of already verified dependencies. A repair request additionally received only the model's preceding source for that module and deterministic compiler diagnostics. Reference Lean code, human mathematical repair hints, and later B2 material were excluded.

Each attempted module was allowed one initial generation and at most six repairs. Mechanical acceptance required zero compiler errors, zero warnings, the configured static checks, and the private-aware axiom-dependency audit. B1 also required the model to emit the exact self-declaration \code{Deviations from L1: none}; this was a protocol gate based on the model's self-report, not an independent mathematical evaluation of semantic fidelity. A module whose prerequisite was not verified was marked blocked and was not attempted.

B1 used \code{gpt-6-astra} through the OpenAI Responses API with high reasoning effort and \code{store=false}. The plan request allowed 12,000 output tokens; module requests allowed 48,000. The recorded B1 run contains one planning request and 14 module requests: one for M01, six for M02, and seven for M03. Request indices are zero-based. Thus M02 used \code{iteration\_000} through \code{iteration\_005}, with \code{iteration\_005} the sixth and final request; M03 used \code{iteration\_000} through \code{iteration\_006}.

\subsection{Stage B2: assisted recovery and provenance}\label{sec:b2-method}
B1 was completed before B2 began. B2 was defined as an assisted recovery rather than a continuation of the autonomous experiment. It could reuse B1 source with provenance and inspect/adapt an earlier reference Lean development. B2 was produced interactively with Claude Code using \code{claude-opus-5-5} under the direction of the first author. No metered OpenAI or Anthropic pipeline API request was made during B2; nevertheless, B2 was an explicitly assisted workflow.

The earlier reference development predates Stage A and targets the source document rather than L1. Its directory contains 37 Lean files: 36 substantive modules plus the Lake-template file \code{Basic.lean} (\code{def hello := "world"}). Of the 36 substantive modules, 12 belong to the baseline checkpoint, whose human/tool origin is not recorded, and 24 later modules were written with Claude Code under the direction of the first author. Within B2, M01 and M02 are byte-identical to B1; M03 and M07 are materially adapted; M09 is substantially rewritten; four modules have indeterminate reuse classification; and 14 are recorded as new assisted modules.

B1 and B2 shared the mechanical compile/static/axiom checks, but they did \emph{not} use the same semantic fidelity rule. B1 required the exact no-deviation self-declaration. B2 maintained a separate fidelity record that permitted exact, mathematically equivalent, or stronger-but-faithful counterparts. Those B2 labels were assigned with Claude Code assistance and were available to the adjudication by the first author in Stage D; they are therefore provenance evidence, not an independent semantic evaluation.

\subsection{Formal certification and trusted base}\label{sec:cert}
The B2 corpus was checked for compilation, warnings, static-policy violations, and axiom dependencies. The private-aware aggregate audit covered 621 declarations. The union of axiom dependencies was exactly within \{\texttt{Classical.choice}, \texttt{Quot.sound}, \texttt{propext}\}; no \texttt{sorry}, \texttt{admit}, newly introduced \texttt{axiom}, \texttt{unsafe} declaration, or equivalent proof bypass was accepted.

The pinned toolchain was Lean~4.35.0-rc3 with the corresponding Mathlib release. The internal research archive contains 127 offline tests for the experimental harness; those tests validate pipeline and packaging logic, not the mathematical truth of theorems, and are not part of the public code repository because they depend on excluded research records. The public code release pins the Lean/Mathlib environment through \code{lean-toolchain} and \code{lake-manifest.json}. The tagged \code{code-v1.1.0} release passed the repository's continuous-integration workflow, and fresh-clone build and audit checks also passed.

\subsection{Stage C: comment stripping and Lean-to-mathematics reconstruction}\label{sec:stage-c}
Comments were removed from the B2 corpus, after which declaration signatures and axiom dependencies were re-certified. The Stage C certificate reports 620 declarations because it excludes one named instance, \code{isProbabilityMeasure\_hierarchyLaw}, that is included in the 621-declaration B2 aggregate; the two counts therefore refer to different declaration sets.

Anthropic \code{claude-opus-5-5} received the stripped Lean corpus through the Messages API. The first request used high effort and a 64,000-token output allowance and terminated at the output limit before a complete L2 document was available. One authorized capacity retry used the same rendered input with a 128,000-token allowance and terminated normally. No temperature, top-$p$, or top-$k$ parameter was sent. Raw L2 was preserved. A separate final L2 added only \verb|\usepackage{stmaryrd}|, required by generated \verb|\bigsqcap| commands; no mathematical or prose edit was made in that packaging step.

\subsection{Stage D: semantic review and adjudication}\label{sec:stage-d}
Two separate fresh reviewer chats, one with Grok and one with Gemini, received the same L1/L2 packet and common item-level taxonomy. The rubric required one of eight classifications for every item: \code{exact}, \code{mathematically\_equivalent}, \code{L2\_stronger}, \code{L2\_weaker}, \code{omission}, \code{contradiction}, \code{notation\_or\_presentation\_only}, or \code{uncertain}. Exact Stage D model-version and interface metadata were not preserved, so no exact model version is inferred. Grok's 25 item-level labels and JavaScript Object Notation (JSON) output agree on 24 \code{exact} and 1 \code{mathematically\_equivalent}, while its prose summary incorrectly says 23 and 2; the item-level labels are used. Gemini's recoverable item labels are 22 \code{mathematically\_equivalent} and 3 \code{notation\_or\_presentation\_only}. Later portions of the captured Gemini response contain alphabetically word-sorted corruption that makes its final summary and JSON unparseable; three item labels were recovered from the item-id and single classification token in the same fragment, and five additional items have clean classification lines but partly corrupted evidence text. No reviewer text was repaired.

The first author adjudicated all 25 items using the reviewer outputs and the pre-existing B2 fidelity/provenance record. This was a single, non-blinded human adjudication and was not independently replicated by a second human reviewer. The B2 record had already labeled propositions 10 and 11 as stronger-but-faithful before Stage D, so Stage D did not discover those scope differences; it incorporated pre-existing provenance when assigning final labels.

\subsection{Post-hoc local audits}\label{sec:posthoc-local}
The post-hoc local work was conducted after the historical outcomes were known. It used Claude Code (\code{claude-opus-5-5}) under the direction of the first author to write the new Lean relation modules, the reading-based source-to-L1 mapping, provenance analyses, benchmark construction, and supporting reports. The source-to-L1 mapping is a reading-based interpretive audit rather than a Lean certificate and is not part of the public code release. This work made no additional metered external model/API request, but it was not model-independent. Claude Code also wrote B2; consequently, the post-hoc formalizations make particular readings checkable without making those readings independent.

A corrected-gate replay of all 14 B1 module candidates reproduced the historical decisions except for the known M02 audit defect. M02 \code{iteration\_005} was the only candidate rejected solely because of that defect, and the tooling fix was in place before M03. Direct analysis of all seven M03 candidates showed that every candidate omitted the same major theorem-1 content groups. In mathematical terms, C2 is the explicit predictive density, C3 its Student-$t$ law, C4 the ``same marginal iff same quotient triple'' identification, C7 reconstruction invariance along a fiber, C8 recovery of the quotient coordinates from the full marginal law, and C9 the warning that a single reconstruction functional need not identify the quotient state. The reconstructed graph has 23 modules and 55 edges, and all 20 blocked modules/21 blocked items descend from M03 under the recorded stop rule.

For the L1--B2 relation audit, Claude Code formalized an L1-side schema and selected the corresponding final B2 declarations for each item. The corresponding publishable Lean relation modules are included in the public \code{PostHoc/} library; non-code audit records remain outside the public repository. With the target B2 theorem excluded from each nontrivial proof, Lean established five bidirectional equivalences, one definitional identity, and 18 one-way implications B2 $\Rightarrow$ L1. Converse proofs were not attempted for the 18 one-way items, so these certificates establish preservation in the proved direction rather than equivalence. Proposition-7 is only partially covered because one informal tie-handling sentence was not formalized. Proposition-2 is not included in those independent certificate counts. Its target-excluding relation theorem assumes the same NIG KL/closed-form identity that constitutes the core proposition-2 target; under that assumption, the relation theorem is not informative about whether the two source statements express the same identity. We therefore report proposition-2 from a Claude Code-assisted side-by-side reading of the generated L1 formula and the recorded B2 target theorem/closed-form/fiber definitions, while separately noting that the B2 target theorem is kernel-checked. The reading is interpretive and non-independent; it is not a machine-checked L1--B2 relation certificate. Proposition 11 additionally has a reverse-direction result when nonnegativity of the reduced KL regularizer is supplied.

The Lean--L2 audit covers 3 definition items through 29 definition certificates and 22 statement items through L2/B2 schemas. Eleven statement schemas were transcribed literally from L2; eleven were adopted after a clause-by-clause reading of L2 and therefore rely on that non-independent reading by Claude Code. Seventeen statement items carry target-excluding relation audits; five identity-by-construction items have no substantive proof dependency to audit. The recorded finding that L2 drops no B2 hypothesis applies to the mapped schemas, not directly to unformalized English. The audit also found that 6 of 7 forward numeric scoping references in L2 cite numbers inconsistent with the rendered numbering, although the intended hypothesis attachment remains recoverable by position.

\subsection{Post-hoc external controls E1--E3}\label{sec:external-controls}
Three executed post-hoc controls probed different failure hypotheses. E1 and E2 were each one-shot API runs with no retry; E3 used one fresh web chat per reviewer. Their costs and evidence are kept separate from the historical Stage A/B1/C ledger.

\paragraph{E1: de-identified same-model reconstruction.} A mechanical bijective renaming replaced 620 unique corpus-defined declaration names with neutral identifiers, renamed one namespace and 59 sections, and preserved typechecking. The E1 inventory still contains 621 declaration entries because one private declaration name occurs twice. This 620-name count has a different basis from the Stage C 620-declaration certificate: Stage C obtains 620 by excluding the named instance \code{isProbabilityMeasure\_hierarchyLaw} from the 621-declaration B2 aggregate, whereas E1 obtains 620 by counting unique renamed names across 621 declaration entries. Mathlib/Lean names and structure fields were not renamed. Inverting the private map reproduces the stripped corpus byte-for-byte. E1 used the same Stage C system prompt, the same user text outside the Lean blocks, the same model identifier \code{claude-opus-5-5}, high effort, and a 128,000-token allowance. Its input included the private proof-serving declarations, as did Stage C; E1 translated all 25 private theorems, whereas Stage C permitted their omission. A post-hoc Claude Code reading found no detected mathematical content loss, but that reading is not independent of B2 or of the E1 infrastructure.

\paragraph{E2: cross-model reconstruction.} E2 supplied the original stripped B2 corpus to OpenAI \code{gpt-6-astra}. The system and user text were byte-identical to the Stage C request; only the provider, endpoint, and model changed. One high-reasoning request with a 128,000-token allowance produced a complete reconstruction of all 25 target items and 300 public theorems. A non-independent Claude Code reading found no detected content loss. The output contained one undefined presentation macro, \verb|\bind|, which was preserved rather than repaired.

\paragraph{E3: controlled reviewer-sensitivity benchmark.}
E3 comprised 47 deliberately constructed statement pairs: 15 no-content-change controls (6 exact, 4 notation-only, and 5 mathematically equivalent) and 32 semantic-change controls (10 stronger, 14 weaker, and 8 conflict). The coarse mapping grouped exact, notation-only, and mathematically equivalent as no-content-change while retaining stronger, weaker, and conflict as distinct semantic-change classes. The benchmark and intended key were constructed after the historical Stage D outcomes were known by Claude Code under the direction of the first author and received a separate audit by the first author with ChatGPT assistance before reviewer exposure; the exact ChatGPT model/version was not recorded. Gemini and Grok each evaluated the same controlled-pair task once in a fresh web chat. Fine accuracy, coarse accuracy, semantic-change sensitivity, no-change specificity, and Cohen's $\kappa$ were computed deterministically from the recorded labels. Sensitivity was defined as labeling a semantic-change control as any semantic-change class, irrespective of whether the direction was correct. The scoring rules were specified before reviewer exposure; the scoring implementation was prepared afterward from those rules.

\subsection{Model, tool, and request settings}\label{sec:settings}
Table~\ref{tab:settings} reports only configuration facts supported by the recorded evidence; undocumented proprietary architecture details are not inferred.

\begin{table}[t]
\centering
\small
\caption{Model and implementation settings supported by the recorded evidence.}
\label{tab:settings}
\small
\begin{tabularx}{\textwidth}{p{0.12\textwidth}p{0.20\textwidth}X}
\toprule
Stage & System/model & Recorded configuration\\
\midrule
A & OpenAI \code{gpt-6-astra} & Responses API; high reasoning; \code{store=false}; temperature omitted; max output 96,000; one request.\\
B1 plan & OpenAI \code{gpt-6-astra} & Responses API; high reasoning; max output 12,000; one planning request.\\
B1 modules & OpenAI \code{gpt-6-astra} & Responses API; high reasoning; max output 48,000; one initial generation plus at most six repairs; 14 module requests.\\
B2 & Claude Code / \code{claude-opus-5-5} & Interactive coding-assistant workflow under the direction of the first author; B1/reference reuse allowed with provenance; outside the metered historical API ledger.\\
C & Anthropic \code{claude-opus-5-5} & Messages API; effort high; no temperature/top-$p$/top-$k$ parameter sent; max output 64,000 then 128,000 on authorized retry.\\
D & Grok and Gemini & Separate fresh manual chats; common packet/rubric; exact historical model versions/interface settings not preserved.\\
Post-hoc local & Claude Code / \code{claude-opus-5-5} & Relation formalizations, provenance analyses, E3 construction, and reports under the direction of the first author; no additional metered external API request.\\
E1 & Anthropic \code{claude-opus-5-5} & One request; effort high; max output 128,000; mechanically de-identified corpus.\\
E2 & OpenAI \code{gpt-6-astra} & One request; high reasoning; max output 128,000; original stripped corpus.\\
E3 & Gemini / Grok & Gemini model label recorded from the interface by the first author; saved artifact confirms Flash mode; Grok 4.5 label preserved in the artifact; fresh web chats; one attempt each.\\
Lean & Lean~4 + Mathlib & Lean~4.35.0-rc3 with Mathlib \code{v4.35.0-rc3}.\\
\bottomrule
\end{tabularx}
\end{table}

\subsection{Study boundaries and accounting}\label{sec:accounting}
The stages were completed sequentially so that autonomous and assisted work could be reported separately. Post-hoc analyses were performed only after the original Stage A--D workflow had concluded and did not alter its outputs or semantic classifications. Cost accounting follows the same separation: the historical metered API total covers Stage A, B1, and Stage C, while B2, Stage D manual chats, interactive coding-assistant use, infrastructure, and human time are outside that ledger. E1 and E2 are reported separately as post-hoc API costs.

\section{Results}\label{sec:results}

The results follow the staged workflow in Figure~\ref{fig:workflow} and are organized by the four research questions. Table~\ref{tab:inventory-summary} defines the 25-item denominator, while Table~\ref{tab:settings} records the model and implementation settings under which the historical and post-hoc runs were executed. We first contrast the autonomous and assisted formalization outcomes, then report the historical semantic record, the formal relation audits, the E1--E3 controls, and the metered cost ledger. Appendix Tables~\ref{tab:all-items} and \ref{tab:relation-items} provide the item-level outcomes and per-item relation evidence underlying the aggregate results.

\subsection{RQ1: autonomous B1 trajectory}\label{sec:b1-results}
M01, containing the hierarchy and original objective, was accepted on its first module request. M02, containing inverse-gamma identities, used six requests indexed \code{iteration\_000} through \code{iteration\_005}. The corrected-gate replay later showed that the sixth and final candidate, \code{iteration\_005}, was the only M02 candidate that satisfied the corrected acceptance gate; its historical rejection was caused solely by the private-declaration audit defect. The tooling fix was in place before M03 and did not consume a model request.

M03 targeted theorem-1, the dependency-critical quotient/predictive-law result. The initial generation and six repairs all failed the historical gate. More importantly, the post-hoc content analysis showed that none failed solely because B1 required the strict no-deviation self-declaration. All seven candidates omitted the explicit predictive density (C2), the Student-$t$ law (C3), the ``same marginal iff same quotient triple'' result (C4), reconstruction invariance along fibers (C7), recovery of quotient coordinates from the full marginal law (C8), and the caveat that a single reconstruction functional need not identify the quotient state (C9). M03 was therefore repair-exhausted under the recorded protocol for substantive as well as mechanical reasons.

The reconstructed dependency graph contains 23 modules and 55 edges. Every M04--M23 module depends directly or indirectly on M03; those 20 modules contain 21 target items and were not attempted. The final B1 outcome is therefore 3 accepted items, 1 repair-exhausted item, and 21 dependency-blocked items. The 3/25 (12\%) accepted proportion is protocol-specific, and the blocked items are not 21 independent formalization failures. The item-level historical statuses are listed in Appendix Table~\ref{tab:all-items}, which makes the distinction between accepted, repair-exhausted, and dependency-blocked items explicit.

\subsection{RQ2: assisted B2 recovery and kernel certification}\label{sec:b2-results}
B2 completed all 23 modules and produced formal counterparts for all 25 L1 items. Its pre-Stage-D fidelity record classified 15 items as exact, 8 as mathematically equivalent, and propositions 10 and 11 as stronger-but-faithful. The 621-declaration aggregate audit passed with axiom dependencies restricted to \texttt{Classical.choice}, \texttt{Quot.sound}, and \texttt{propext}. The historical B2 label \emph{exact} is a semantic/provenance label, not a machine-checked equivalence theorem: eight of the 15 B2-exact items later received only one-way B2 $\Rightarrow$ L1 certificates.

Table~\ref{tab:b1b2} emphasizes that B1 and B2 answer different questions. B1 measures one constrained autonomous trajectory; B2 demonstrates assisted feasibility and supplies a complete kernel-checked corpus for downstream semantic auditing.

\begin{table}[t]
\centering
\caption{Autonomous B1 and assisted B2 are separate evidentiary claims.}
\label{tab:b1b2}
\small
\begin{tabular}{p{4cm}p{5cm}p{6cm}}
\toprule
Characteristic & B1 autonomous & B2 assisted\\
\midrule
Lean authoring & OpenAI \code{gpt-6-astra} through controlled pipeline & Claude Code under the direction of the first author\\
Permitted prior material & generated L1, plan, verified dependency signatures, own prior source/diagnostics & generated L1/plan, B1 code with provenance, earlier reference Lean inspect/adapt\\
Semantic fidelity policy & Exact model self-declaration of no L1 deviation required & Exact, equivalent, or stronger-but-faithful permitted in a separate record\\
Metered historical API requests & 15 & 0\\
Modules completed & 2/23 & 23/23\\
Items with accepted formal counterparts & 3/25 & 25/25\\
Repair exhausted & theorem-1 & none\\
Dependency blocked & 21 items & none\\
B2 fidelity summary & --- & 15 exact, 8 equivalent, 2 stronger-but-faithful\\
\bottomrule
\end{tabular}
\end{table}

\subsection{RQ3: original Stage C/D semantic record}\label{sec:stagecd-results}
The stripped Stage C corpus passed re-certification. The first translation request reached the 64,000-token output limit before a complete L2 document was available. The authorized 128,000-token retry terminated normally and yielded a complete L2 containing all 25 target items and translations for all 300 public B2 theorems; 25 private proof-serving theorems were omitted as permitted. Raw L2 remained immutable, and the final L2 differs only by insertion of the required \code{stmaryrd} package line.

The Stage D adjudication classified 21 items as mathematically equivalent, 2 as notation or presentation only (eq-1 and eq-3), and 2 as L2-stronger (propositions 10 and 11); none was labeled weaker, omitted, contradicted, or unresolved. These two stronger scopes were already recorded in B2 before Stage D. Stage D therefore adopted pre-existing scope provenance rather than discovering the strengthenings independently. Appendix Table~\ref{tab:all-items} places those Stage D labels beside the corresponding B1 status and pre-Stage-D B2 fidelity record for every target item.

For proposition 10, B2 formalizes the reversal construction for every complete prior, whereas L1 states an existence-style claim that failure can occur with a common complete prior. The B2 statement is stronger and implies L1; no converse theorem was established. L2 retains the broader scope implicitly through the free prior parameter. For proposition 11, let $R(q)$ denote the reduced quotient regularizer, the KL divergence minimized over the fiber. L1 states
\[
R(q)\ge \frac{\nu_0\alpha(\gamma-\gamma_0)^2}{2c}
\]
under $\gamma\neq\gamma_0$, while B2 states the same inequality without that restriction. At $\gamma=\gamma_0$, the added case reduces exactly to $R(q)\ge0$, which follows from KL nonnegativity. A post-hoc reverse-direction lemma therefore derives the B2 lower-bound clause from the L1 clause together with $R(q)\ge0$. The Stage D item label remains ``L2-stronger'' because the B2/L2 statement has a broader stated domain; the post-hoc result clarifies that the additional lower-bound case is mathematically immediate under the established background theory rather than a new substantive inequality. L2 states the unrestricted form explicitly.

A separate post-hoc scope observation concerns theorem 6. In L1 notation $A=\alpha_0$ and $n=\nu_0$, and the sharp inverse-allocation bound is expressed through a function $M(A,n)$. B2/L2 also state the formula-level monotonicity at the continuous boundary $A=0$. Every admissible prior has $\alpha_0>0$, so $A=0$ is outside the modeled prior domain. This observation does not change the Stage D label.

Stage D also contains two data-quality caveats. Grok's prose summary disagrees with its own item labels/JSON by one count, so the item-level labels are used. Gemini's later response contains word-sorted corruption that destroys its final summary and JSON; the recoverable item-level classifications were retained without repairing the raw response.

\subsection{RQ3: formal relation audits across L1, Lean, and L2}\label{sec:relation-results}
The post-hoc target-excluding L1--B2 audit yielded machine-checked relation evidence for 24 inventory entries: five bidirectional equivalences, one definitional identity, and 18 B2 $\Rightarrow$ L1 certificates. Converse proofs for those 18 were not attempted. Of these 24 entries, 23 are fully covered and proposition-7 is partially covered: the formalized limits, asymptotics, ordering statement, and uncertainty-fraction limits are covered, but L1's informal sentence ``Ties in a leading limiting score can still be distinguished by lower-order terms'' was not formalized. Proposition-4's forward certificate uses the recorded reading with positive likelihood and Lean's totalized $\log 0=0$ convention. Proposition-2 is reported outside the independent certificate count. Its L1 statement gives the explicit NIG KL and fiber formula, and the final B2 target theorem/definitions give the corresponding identity and formulas; however, the target-excluding relation theorem assumes the central KL identity itself, so we do not use that theorem as evidence of semantic equivalence. The formula correspondence reported here comes from a Claude Code-assisted side-by-side reading under the direction of the first author and was not separately machine-checked. Table~\ref{tab:relation-summary} summarizes the coverage and direction of the local audits, while Appendix Table~\ref{tab:relation-items} shows the exact relation evidence item by item, including the proposition-2 exception and the partial proposition-7 coverage.

The Lean--L2 audit also covers all 25 items. For the 3 definition items, 29 definition certificates relate the L2 definitions to B2 definitions. For 22 statement items, L2 schemas are related to B2 statement types; 11 schemas are literal transcriptions from L2, while 11 were adopted after a clause-by-clause Claude Code reading. Seventeen statement items carry target-excluding relation audits; five identity-by-construction items do not require substantive target-exclusion proofs. No dropped B2 hypothesis was found in the mapped schemas. Because half of the statement schemas depend on a non-independent reading of L2, this is qualified evidence rather than a fully automatic or independent semantic certification.

The audit also exposed a presentation defect: 6 of 7 forward numeric references in L2's scoping sentences cite theorem numbers inconsistent with the rendered numbering. The intended hypotheses remain recoverable by position. This defect is reported separately from the item-level semantic relation.

\begin{table}[t]
\centering
\caption{Post-hoc local validation of the artifact relations.}
\label{tab:relation-summary}
\small
\begin{tabular}{p{4.5cm}p{3cm}p{7.5cm}}
\toprule
Audit & Coverage & Main finding\\
\midrule
Source $\rightarrow$ L1 mapping & 7/7 named source results & All seven named source results appear in L1; the 25-item inventory is finer grained.\\
L1/B2 target-excluding certificates & 23 full + 1 partial & 5 bidirectional, 1 definitional, and 18 B2 $\Rightarrow$ L1 relations; proposition-7 is partial; the 18 converses were not attempted.\\
Proposition-2 statement correspondence & 1 item & Non-independent Claude Code-assisted formula comparison plus a kernel-checked B2 target theorem; not counted as an L1--B2 relation certificate.\\
Lean/L2 audit & 25/25 items & 29 definition certificates for 3 items and 22 statement relations; 11 schemas literal, 11 adopted after reading.\\
B1 corrected-gate replay & 14 candidates & M02 \code{iteration\_005} uniquely affected by the audit defect; all other historical decisions reproduced.\\
M03 content analysis & 7 candidates & Every candidate omitted C2--C4 and C7--C9.\\
Dependency graph & 23 modules, 55 edges & All 21 blocked items follow from M03 under the recorded stop rule.\\
Declaration-count accounting & B2: 621; Stage C: 620; E1: 620 unique names & Stage C excludes \code{isProbabilityMeasure\_hierarchyLaw}; E1 counts 620 unique renamed names across 621 entries because one private name occurs twice.\\
\bottomrule
\end{tabular}
\end{table}

\subsection{RQ3: E1 and E2 reconstruction controls}\label{sec:e12-results}
E1 tested whether Stage C reconstruction was strongly dependent on source-revealing Lean names. The de-identified corpus mechanically renames corpus-defined identifiers but leaves Mathlib/Lean names, local binders, and structure fields intact. It typechecks identically, and the private inverse map reproduces the stripped corpus byte-for-byte. A single same-model request produced a complete reconstruction covering all 25 target items, all 300 public theorems, and all 25 private proof-serving theorems. A subsequent Claude Code reading detected no mathematical content loss. Because Claude Code also wrote B2 and the E1 infrastructure, this semantic reading is explicitly non-independent. E1 therefore narrows a name-leakage hypothesis in this case but does not show that identifiers are generally irrelevant.

E2 tested model-family dependence by translating the original stripped corpus with OpenAI \code{gpt-6-astra}; the Stage C system and user texts were otherwise byte-identical. The one-shot response covered all 25 target items and all 300 public theorems and made proposition 10's universal scope explicit. A non-independent Claude Code reading detected no mathematical content loss. The single undefined \verb|\bind| macro is a presentation defect. E2 shows that a complete reconstruction is not unique to the Stage C model family in this case; it is not evidence of general model independence.

\subsection{RQ3: E3 reviewer-sensitivity benchmark}\label{sec:e3-results}
Under the controlled-pair design described in Section~\ref{sec:external-controls}, E3 evaluated 47 statement pairs comprising 15 no-content-change controls and 32 semantic-change controls. Table~\ref{tab:e3} reports coarse and fine classification accuracy together with semantic-change sensitivity and no-change specificity.

Gemini classified all 47 controls correctly on the coarse taxonomy and Grok 46/47. Both had sensitivity 32/32 and specificity 15/15. Grok's one coarse error called a weakening control stronger, so it still counted as detecting a semantic change. Fine scores were 44/47 for both. Inter-reviewer agreement was 46/47 with Cohen's $\kappa=0.971$ on coarse classes and 41/47 with $\kappa=0.844$ on fine labels~\cite{cohen1960}.

\begin{table}[t]
\centering
\caption{E3 controlled-pair reviewer results. Sensitivity measures detection of any semantic change, not correct change direction.}
\label{tab:e3}
\begin{tabular}{lrrrr}
\toprule
Reviewer & Coarse & Fine & Sensitivity & Specificity\\
\midrule
Gemini & 47/47 & 44/47 & 32/32 & 15/15\\
Grok & 46/47 & 44/47 & 32/32 & 15/15\\
\bottomrule
\end{tabular}
\end{table}

The isolated-pair setting is more favorable than Stage D's long whole-document comparison and may overestimate whole-document sensitivity. In addition, Stage D's exact reviewer versions are unknown, whereas E3 preserves only a Gemini model label recorded from the interface by the first author, with Flash mode confirmed in the saved artifact, and a Grok 4.5 label preserved in the corresponding artifact. E3 therefore tests reviewer families under a controlled pairwise task; it does not validate the historical Stage D judgments or prove that the same model versions were used. The exact ChatGPT model/version used during the first author's audit of the intended key was not recorded. Additional execution metadata for E1--E3 are summarized in Appendix~\ref{app:posthoc}.

\subsection{RQ4: provenance, reproducibility boundaries, and metered accounting}\label{sec:cost-results}

The provenance record distinguishes autonomous generation from assisted reuse. Within B2, two modules reuse accepted B1 code, two are materially adapted, one is substantially rewritten, four have indeterminate reuse classification, and 14 are recorded as new assisted modules. The public code release independently exposes the Lean developments and code-level relation audits, whereas non-code generation, reviewer, benchmark, and accounting records remain outside the release. These boundaries determine which parts of the workflow are independently buildable and inspectable versus documented through the study record.

Table~\ref{tab:costs} reports the historical metered ledger and deliberately excludes assisted coding, manual reviewer chats, infrastructure, subscriptions, and human time. Stage A cost \$1.355855, B1 cost \$13.271525, and Stage C cost \$4.137840, yielding 18 metered requests and a historical total of \$18.765220. The post-hoc external API controls are reported separately: E1 cost \$2.042540 and E2 cost \$3.435205, for a combined \$5.477745. E3 used manual web chats and therefore has no recorded API cost.

\begin{table}[t]
\centering
\caption{Historical metered API cost. The historical ledger includes Stage A, B1, and Stage C only; B2 and Stage D are outside it.}
\label{tab:costs}
\begin{tabular}{lrr}
\toprule
Component & Requests & Settled cost (USD)\\
\midrule
Stage A & 1 & 1.355855\\
B1 (plan + modules) & 15 & 13.271525\\
Stage C & 2 & 4.137840\\
\midrule
Historical total & 18 & 18.765220\\
\bottomrule
\end{tabular}
\end{table}
\section{Discussion}\label{sec:discussion}

Taken together, the results show that the meaning of ``successful formalization'' depends on which layer of the workflow is being claimed. Figure~\ref{fig:workflow} separates the historical autonomous, assisted, reconstruction, and semantic-review stages; Tables~\ref{tab:b1b2}, \ref{tab:relation-summary}, \ref{tab:e3}, and \ref{tab:costs} quantify the corresponding outcomes rather than collapsing them into one score. The discussion therefore focuses on what each evidentiary layer establishes, what it does not establish, and how the layers should be interpreted together.

\subsection{Autonomous completion and assisted feasibility are different claims}
The B1 and B2 outcomes would be misleading if collapsed into a single success rate. As Figure~\ref{fig:workflow} and Table~\ref{tab:b1b2} make explicit, B1 records one fixed autonomous trajectory: three items were accepted, theorem-1 exhausted its repair allowance, and the dependency policy stopped the remainder of the graph. B2 asks a different question: whether a complete formal development can be produced with interactive assistance, provenance-aware reuse, and access to a prior reference formalization. Its 25/25 completion is evidence of assisted feasibility and of the existence of a kernel-checked artifact, not evidence that B1 would eventually have reached 25/25.

The M02 and M03 analyses sharpen this distinction. M02 demonstrates that infrastructure can create apparent model failures: its final candidate was mathematically unchanged when the corrected audit accepted it. M03 shows the opposite case. Even under a more permissive semantic criterion, every attempt omitted the same substantive content, so the failure cannot be attributed only to B1's strict self-declaration rule.

\subsection{Formal preservation is not the same as formal equivalence}
The L1--B2 relation certificates provide stronger evidence than prose comparison alone, but their direction and coverage matter. Table~\ref{tab:relation-summary} gives the aggregate coverage, and Appendix Table~\ref{tab:relation-items} shows why the aggregate must not be read as blanket equivalence. Five relations are bidirectional and one is definitional. For 18 items, the proved fact is only B2 $\Rightarrow$ L1, and the converse was not attempted. Proposition-4 uses a documented interpretation of the likelihood convention, and proposition-7 is only partially covered because the informal lower-order tie sentence was not formalized. Proposition-2 requires a different description: Claude Code, which also authored B2, judged the generated L1 and B2 closed-form/fiber formulas to match in a side-by-side reading, and the B2 target theorem is kernel-certified. Because that reading is interpretive and non-independent, and because the target-excluding post-hoc theorem assumes the KL identity at issue, proposition-2 is not counted as a machine-checked L1--B2 relation certificate. The appropriate summary is thus 23 full target-excluding relation certificates plus one partial certificate, with proposition-2 supported separately by a non-independent formula reading and the kernel-checked B2 theorem, not blanket bidirectional certification of all 25 items.

The historical B2 fidelity labels must be read with the same care. Fifteen items were called ``exact'' before Stage D, but eight of those later received only one-way post-hoc certificates. The historical label remains part of the study record; it should not be reinterpreted as a machine-checked proof of two-way equivalence. Stage D's finer categories likewise remain human-language judgments informed by provenance rather than consequences of the post-hoc certificates.

The same interpretive boundary remains on the L2 side. Lean can check a formalized L2 schema against the B2 type, but it cannot certify that the schema exactly captures an English sentence. The 11 literal transcriptions provide a stronger trace from text to schema than the 11 adopted-after-reading cases. Reporting that distinction is more informative than a blanket ``25/25 Lean--L2 certified'' claim.

These findings are consistent with prior work that separates semantic faithfulness from proof success in autoformalization and specification validation~\cite{poiroux2025,mensfelt2026,faithfulness2026,cunha2025specvalidation}. They also complement theorem-proving and autoformalization benchmarks~\cite{wu2022,proofnet,leandojo}: a kernel-accepted theorem can still encode a stronger, weaker, or differently scoped statement than its intended source. The methodological implication is that formalization studies should report statement fidelity and proof validity as separate evaluation dimensions rather than treating compilation or proof completion as an end-to-end semantic score.

\subsection{Scope differences are informative rather than automatically erroneous}
Propositions 10 and 11 illustrate why a binary correct/incorrect label is too coarse. Their B2 and Stage D labels can be compared directly in Appendix Table~\ref{tab:all-items}, while the post-hoc logical directions appear in Appendix Table~\ref{tab:relation-items}. B2's proposition 10 is genuinely broader in quantifier scope and implies L1. Proposition 11 removes $\gamma\neq\gamma_0$ from the stated domain; for its lower-bound clause, the added case is exactly $R(q)\ge0$ and is derivable from KL nonnegativity. We therefore retain the historical ``stronger'' label as a scope/provenance fact while distinguishing it from proposition 10's substantive quantifier strengthening. The theorem-6 $A=0$ extension is different again: it extends the formula to a boundary that no admissible prior reaches because $A=\alpha_0>0$ in the modeled domain.

Chronology matters as much as logical direction. The proposition-10/11 strengthenings were already present in the B2 fidelity record before Stage D and must not be attributed to Stage D or to the later post-hoc audits. The post-hoc work formalized and clarified their relations; it did not discover them first.

\subsection{Reviewer sensitivity is context-dependent}
Stage D's reviewers did not flag the known scope differences, whereas Table~\ref{tab:e3} shows high E3 sensitivity to isolated semantic perturbations. This contrast is compatible rather than contradictory. LLM-as-a-judge research has documented both useful agreement with human preferences and systematic dependence on order, style, prompt framing, and adversarial perturbation~\cite{zheng2023judge,chen2024judge,raina2024judge}. E3 removes much of the document-level burden by presenting short controlled pairs with a focused taxonomy. Its 32/32 sensitivity therefore supports the narrow claim that both reviewer families can detect semantic change in that favorable setting; it does not establish whole-document reliability.

\subsection{Identifier leakage and cross-model reconstruction narrow specific explanations}
Comment stripping leaves semantic cues in declaration names. The post-hoc identifier audit uses the 621-declaration B2 aggregate and found no explicit L1 item IDs, but 466/621 declarations had names using source vocabulary and many theorem names hinted at conclusions. E1 mechanically renames 620 unique corpus-defined declaration names across 621 declaration entries because one private name is duplicated; this is distinct from the Stage C count of 620, which instead excludes one named instance from the 621-declaration B2 aggregate. Mathlib names and formal structure remain intact. Its successful same-model reconstruction makes a purely source-name-driven explanation less plausible in this case, but the retained library names and structural cues prevent a claim that all semantic leakage was eliminated. E2 provides a complementary model-family control: a different provider/model reconstructed the original stripped corpus completely in one run. Neither E1 nor E2 is a general independence proof.

\subsection{Provenance, reproducibility, and accounting are part of the evidence}
The reference-development history, B2 reuse record, and post-hoc authorship demonstrate that provenance is part of the evidentiary record rather than ancillary software-engineering metadata. A claim of 25/25 AI formalization has materially different implications depending on whether the final files were newly generated, adapted from B1, drawn from an earlier development, or interactively constructed with an AI coding assistant. The post-hoc audits similarly gain checkability from Lean without gaining independence from their Claude Code-assisted authoring process.

The same precision is needed for reproducibility and cost. Table~\ref{tab:settings} documents the recorded model/tool settings, and Table~\ref{tab:costs} defines the metered ledger boundary. The historical \$18.765220 figure is the metered API cost of Stage A, B1, and Stage C only. The E1/E2 total \$5.477745 is a separate post-hoc ledger quantity. Interactive coding-assistant use, manual chats, subscriptions, infrastructure, and human time are not represented by either total.

\section{Limitations}\label{sec:limitations}
This study is a single research-mathematics case with one realized trajectory for each historical stage, so its completion rates should not be interpreted as population-level estimates of model capability. The B1 outcome is also protocol-dependent: prompts, repair allowance, dependency stopping, diagnostics, and the pinned Lean/Mathlib environment jointly determine what was attempted and accepted. Stage A was results-withheld rather than blind, because Claude Code helped prepare the specification with access to the source theory; the experiment therefore evaluates a controlled formalization workflow, not independent rediscovery of the mathematics.

A second limitation is the concentration of assistance and interpretation in the same model family and research team. B2 used Claude Code together with B1 reuse and an earlier reference development, and Claude Code also authored the post-hoc formalizations and several semantic readings. The L1--B2 certificates are directional for 18 items, proposition-7 is partially covered, proposition-4 depends on a recorded interpretation, and proposition-2 rests on a disclosed non-independent formula reading plus kernel certification of the B2 theorem rather than an independent machine-checked correspondence proof. The Lean--L2 audit is likewise partly interpretive for 11 of 22 statement schemas, and the final Stage D labels were adjudicated by the first author without a second independent human adjudicator.

Third, the reviewer and reconstruction controls are informative but limited. Exact Stage D reviewer versions and interface settings were not preserved; Grok has an internal count inconsistency and the later Gemini capture is partially corrupted. E3 was designed post hoc, uses deliberately constructed isolated pairs, and is therefore easier than whole-document review, so its high sensitivity should not be generalized to Stage D-like settings. E1 and E2 are one-shot controls; E1 retains Mathlib names and formal structure, and E2 changes model/provider without eliminating all other dependencies. These controls narrow specific explanations but do not establish broad reviewer or reconstruction independence.

Finally, the trusted and reproducibility boundaries remain finite. The proofs use Lean~4.35.0-rc3 with Mathlib pinned through the tagged public code release and were not rechecked by an independent kernel implementation, while the formal model abstracts the reconstruction term and does not formalize a complete neural network, training dynamics, empirical data, or the planned Stage~2 simulation. The public companion repository is deliberately code-only: it excludes model prompts and transcripts, experimental results and ledgers, reviewer materials, benchmark data, internal planning records, and other non-code research artifacts. It supports independent compilation and inspection of the B2 and reference Lean corpora, the public post-hoc L1--B2 and Lean--L2 code-level audits, and the de-identified E1 Lean corpus. It does not provide the non-code records required to replay the historical LLM generations, the reading-based source-to-L1 audit, manual reviewer sessions, E3 scoring workflow, or other non-code evaluation procedures. Because the natural-language L1 and L2 artifacts are not part of the public code release, the published \code{PostHoc/} modules permit independent checking of the formal relations once the encoded schemas are accepted, but the public repository alone does not permit independent verification that every L1/L2 schema exactly transcribes its corresponding prose statement. These constraints bound the claims to the formalized theory and documented study record rather than to the behavior of a deployed learning system.

\section{Future Work}\label{sec:future}
A broader benchmark should repeat the autonomous protocol across multiple research-level mathematical cases, model families, prompt variants, seeds, repair budgets, and dependency policies. Such a study could estimate completion and failure distributions rather than documenting one trajectory, and it could compare strict dependency stopping with interface-stub designs.

A second direction is to reduce the interpretive layer between prose and formal schemas. Formal refinement interfaces, executable counterexamples, or independently generated positive/negative specification probes could test quantifier drift, domain restrictions, strengthening, and weakening more directly. The E3 design suggests that targeted counterfactual pairs are useful, but future versions should make answer keys independently reproducible after evaluation is completed.

A third direction is trusted-tooling replication. Re-running the complete corpus on a stable Lean release, extending continuous integration to additional code-level relation checks, and optionally checking the formal corpus with an independent kernel implementation would strengthen the trusted-computing-base story without changing the mathematical claims.

Finally, the application direction is the planned Stage~2 simulation study tied to the NIG theory itself. That work can evaluate whether the formally characterized quotient reduction, canonical allocation, and uncertainty geometry produce measurable behavior in realistic computational experiments while retaining the present Lean corpus as a formal theoretical foundation.

\section{Conclusion}\label{sec:conclusion}
This case study separates several evidentiary claims that are often conflated in descriptions of AI-assisted mathematical formalization. Under the fixed autonomous B1 protocol, 3 of 25 target items were accepted before theorem-1 exhausted its repair budget and the dependency rule left 21 downstream items unattempted. A separately identified assisted B2 recovery completed all 23 modules and produced kernel-checked formal counterparts for all 25 targets. Stage C reconstructed the formal corpus into mathematical prose, while Stage D recorded 21 mathematically equivalent items, 2 notation/presentation-only items, and 2 broader-in-scope items whose broader scope had already been recorded in B2.

The subsequent audits clarify what those completion numbers do and do not establish. The target-excluding L1--B2 audit provides 23 full relation certificates and one partial certificate, with five bidirectional relations, one definitional identity, and 18 one-way B2 $\Rightarrow$ L1 relations; proposition-2 remains supported separately by a disclosed non-independent formula comparison and the kernel-checked B2 theorem. The Lean--L2 audit is complete at the item level but partly interpretive at the prose-to-schema boundary, while E1--E3 provide targeted evidence about identifier dependence, model-family dependence, and reviewer sensitivity. The central methodological conclusion is therefore not that the workflow achieved an autonomous 25/25 formalization, nor that kernel checking alone established semantic fidelity. Rather, autonomy, assisted feasibility, kernel certification, formal preservation, and semantic judgment constitute distinct evidentiary claims and should be reported separately.

\section*{AI Assistance Disclosure}
AI systems were both objects of study and tools used in the workflow. Claude Code using Claude Opus 5.5 assisted preparation of the Stage A specification and authored the 24 later reference-development modules under the direction of the first author. Stage A and B1 used the recorded OpenAI API model; B2 used Claude Code interactively under the direction of the first author; Stage C used the recorded Anthropic API model; and Stage D used separate Grok and Gemini reviewer chats followed by adjudication by the first author. Claude Code also authored the post-hoc Lean relation modules, provenance analyses, benchmark construction, supporting reports, and the non-independent E1/E2 semantic readings. E1 and E2 used the API models described in Section~\ref{sec:external-controls}. The E3 intended key received a separate audit by the first author with ChatGPT assistance before reviewer exposure; the exact ChatGPT model/version was not recorded. AI tools also assisted manuscript preparation. The authors reviewed the artifacts and remain responsible for the scientific claims, interpretations, and final text.

\section*{Artifact and Reproducibility Statement}\label{sec:artifacts}
Source code for the Lean~4 formalization, verification utilities, and post-hoc formal relation audits is publicly available at \url{https://github.com/mkboch/ELVAELeanVerification} under tag \code{code-v1.1.0}. The \code{Official/} library contains the B2 corpus, \code{ELVAELeanVerification/} contains the earlier reference development, and \code{PostHoc/} contains the L1--B2 relation audits, Lean--L2 code-level checks, and de-identified E1 Lean corpus. The repository is intentionally code-only; manuscripts, model prompts and responses, experimental-result records, reviewer materials, benchmark data, internal planning records, and other non-code research artifacts are maintained separately. The project uses the pinned Lean/Mathlib environment and is released under the MIT License.

\appendix

\section{Complete 25-Item Outcome Table}\label{app:items}
This appendix expands the aggregate B1/B2 and Stage D results reported in Section~\ref{sec:results}. Table~\ref{tab:all-items} lists every L1 target with its module assignment, B1 status, pre-Stage-D B2 fidelity label, and final Stage D semantic label. The table is intended to make the denominator and chronology of the reported counts directly inspectable.

\small
\begin{longtable}{rlllll}
\caption{Complete target inventory. B1 reports protocol status; B2 reports the pre-Stage-D fidelity record; the last column reports the Stage D adjudication.}\label{tab:all-items}\\
\toprule
\# & Item & Module & B1 status & B2 fidelity & Stage D label\\
\midrule
\endfirsthead
\toprule
\# & Item & Module & B1 status & B2 fidelity & Stage D label\\
\midrule
\endhead
1 & \code{eq-1} & M01 & accepted & exact & notation only\\
2 & \code{eq-2} & M01 & accepted & exact & equivalent\\
3 & \code{lemma-1} & M02 & accepted & exact & equivalent\\
4 & \code{theorem-1} & M03 & repair exhausted & exact & equivalent\\
5 & \code{proposition-1} & M04 & blocked & exact & equivalent\\
6 & \code{proposition-2} & M05 & blocked & exact & equivalent\\
7 & \code{theorem-2} & M06 & blocked & exact & equivalent\\
8 & \code{corollary-1} & M07 & blocked & exact & equivalent\\
9 & \code{theorem-3} & M08 & blocked & exact & equivalent\\
10 & \code{eq-3} & M08 & blocked & exact & notation only\\
11 & \code{proposition-3} & M09 & blocked & equivalent & equivalent\\
12 & \code{proposition-4} & M10 & blocked & equivalent & equivalent\\
13 & \code{proposition-5} & M11 & blocked & exact & equivalent\\
14 & \code{theorem-4} & M12 & blocked & equivalent & equivalent\\
15 & \code{theorem-5} & M13 & blocked & exact & equivalent\\
16 & \code{proposition-7} & M14 & blocked & equivalent & equivalent\\
17 & \code{theorem-6} & M15 & blocked & equivalent & equivalent\\
18 & \code{proposition-6} & M16 & blocked & equivalent & equivalent\\
19 & \code{proposition-8} & M17 & blocked & equivalent & equivalent\\
20 & \code{corollary-2} & M18 & blocked & exact & equivalent\\
21 & \code{proposition-9} & M19 & blocked & equivalent & equivalent\\
22 & \code{proposition-10} & M20 & blocked & stronger-faithful & L2-stronger\\
23 & \code{proposition-11} & M21 & blocked & stronger-faithful & L2-stronger\\
24 & \code{proposition-12} & M22 & blocked & exact & equivalent\\
25 & \code{proposition-13} & M23 & blocked & exact & equivalent\\
\bottomrule
\end{longtable}
\normalsize

\section{Per-Item Post-hoc L1--B2 Formal Relation}\label{app:relations}
This appendix provides the item-level evidence behind the aggregate relation summary in Table~\ref{tab:relation-summary}. Table~\ref{tab:relation-items} distinguishes bidirectional, definitional, one-way, partial, and interpretive evidence so that the formal-preservation claims can be checked without inferring equivalence from the aggregate counts. The corresponding publishable Lean relation and audit modules are included in the public \code{PostHoc/} library.

\normalsize
\begin{longtable}{@{}p{0.05\textwidth}p{0.21\textwidth}p{0.67\textwidth}@{}}
\caption{Post-hoc L1--B2 relation evidence. One-way entries certify only B2 $\Rightarrow$ L1. Proposition-7 has partial coverage. Proposition-2 is reported separately through an interpretive formula comparison plus a kernel-checked B2 target theorem and is not counted as an L1--B2 relation certificate. Rows follow the inventory/module order.}\label{tab:relation-items}\\
\toprule
\# & Item & Relation evidence\\
\midrule
\endfirsthead
\toprule
\# & Item & Relation evidence\\
\midrule
\endhead
1 & \code{eq-1} & L1 $\leftrightarrow$ B2\\
2 & \code{eq-2} & L1 $\leftrightarrow$ B2\\
3 & \code{lemma-1} & L1 $\leftrightarrow$ B2\\
4 & \code{theorem-1} & B2 $\Rightarrow$ L1; converse not attempted\\
5 & \code{proposition-1} & L1 $\leftrightarrow$ B2\\
6 & \code{proposition-2} & Non-independent Claude Code-assisted formula comparison + kernel-checked B2 target theorem; no L1--B2 relation certificate counted\\
7 & \code{theorem-2} & B2 $\Rightarrow$ L1; converse not attempted\\
8 & \code{corollary-1} & B2 $\Rightarrow$ L1; converse not attempted\\
9 & \code{theorem-3} & B2 $\Rightarrow$ L1; converse not attempted\\
10 & \code{eq-3} & definitional identity\\
11 & \code{proposition-3} & B2 $\Rightarrow$ L1; converse not attempted\\
12 & \code{proposition-4} & B2 $\Rightarrow$ L1 under recorded reading (likelihood $>0$; Lean $\log 0=0$ convention)\\
13 & \code{proposition-5} & L1 $\leftrightarrow$ B2\\
14 & \code{theorem-4} & B2 $\Rightarrow$ L1; converse not attempted\\
15 & \code{theorem-5} & B2 $\Rightarrow$ L1; converse not attempted\\
16 & \code{proposition-7} & partial: B2 $\Rightarrow$ formalized L1 clauses; informal lower-order tie sentence not formalized\\
17 & \code{theorem-6} & B2 $\Rightarrow$ L1; extra formula boundary at $A=0$\\
18 & \code{proposition-6} & B2 $\Rightarrow$ L1; converse not attempted\\
19 & \code{proposition-8} & B2 $\Rightarrow$ L1; converse not attempted\\
20 & \code{corollary-2} & B2 $\Rightarrow$ L1; converse not attempted\\
21 & \code{proposition-9} & B2 $\Rightarrow$ L1; converse not attempted\\
22 & \code{proposition-10} & B2 $\Rightarrow$ L1; broader quantifier scope\\
23 & \code{proposition-11} & B2 $\Rightarrow$ L1; lower-bound reverse direction from L1 $\wedge\ R\ge0$\\
24 & \code{proposition-12} & B2 $\Rightarrow$ L1; converse not attempted\\
25 & \code{proposition-13} & B2 $\Rightarrow$ L1; converse not attempted\\
\bottomrule
\end{longtable}
\normalsize

\section{Post-hoc External-Control Metadata}\label{app:posthoc}
This appendix summarizes the execution metadata for the post-hoc external controls E1--E3. These controls complement the main results by testing de-identification, cross-model reconstruction, and reviewer sensitivity under the procedures described in Section~\ref{sec:external-controls}. The de-identified E1 Lean corpus is included in the public \code{PostHoc/} library; the non-code E1--E3 request, response, benchmark, and scoring records remain outside the public code release.

E1 used Anthropic \code{claude-opus-5-5} in one request with 170,975 input tokens and 67,932 output tokens; its recorded settled cost was \$2.042540. E2 used OpenAI \code{gpt-6-astra} in one completed request with 121,849 input tokens and 38,242 output tokens; its settled cost was \$3.435205. The combined E1+E2 API cost was therefore \$5.477745. E3 used manual web chats and has no recorded API cost. Its scoring rules were specified before reviewer exposure, while the scoring implementation was prepared afterward from those rules.

\end{document}